\pdfoutput=1
\documentclass[12pt,a4paper]{article}

\usepackage{tikz-feynman}
\tikzfeynmanset{compat=1.1.0}

\usepackage{multirow}

\usepackage{ifthen} %
\newboolean{pdflatex}
\setboolean{pdflatex}{true} %

\newboolean{articletitles}
\setboolean{articletitles}{true} %

\newboolean{uprightparticles}
\setboolean{uprightparticles}{false} %

\def\paperauthors{LHCb collaboration} %
\def\paperasciititle{Precision measurement of the triple-product asymmetries in the decay Bs -> phi phi} %
\def\papertitle{Precision measurement of the triple-product asymmetries in the decay $B_s^0 \rightarrow \phi \phi$} %
\def\paperkeywords{{High Energy Physics}, {LHCb}} %
\def\papercopyright{\the\year\ CERN for the benefit of the LHCb collaboration} %
\def\paperlicence{CC BY 4.0 licence}
\def\paperlicenceurl{https://creativecommons.org/licenses/by/4.0/}

\newif\ifEnableSectionTOCLinks
\EnableSectionTOCLinksfalse %

\usepackage[top=1in, bottom=1.25in, left=1in, right=1in]{geometry}

\usepackage{microtype}
\usepackage{lineno}  %
\usepackage{xspace} %
\usepackage{caption} %

\usepackage{graphicx}  %
\usepackage{color}
\usepackage{colortbl}

\usepackage{amsmath} %
\usepackage{amssymb}
\usepackage{amsfonts}
\usepackage{upgreek} %

\usepackage[normalem]{ulem} %

\newcommand*\patchAmsMathEnvironmentForLineno[1]{%
\expandafter\let\csname old#1\expandafter\endcsname\csname #1\endcsname
\expandafter\let\csname oldend#1\expandafter\endcsname\csname
end#1\endcsname
 \renewenvironment{#1}%
   {\linenomath\csname old#1\endcsname}%
   {\csname oldend#1\endcsname\endlinenomath}%
}
\newcommand*\patchBothAmsMathEnvironmentsForLineno[1]{%
  \patchAmsMathEnvironmentForLineno{#1}%
  \patchAmsMathEnvironmentForLineno{#1*}%
}
\AtBeginDocument{%
\patchBothAmsMathEnvironmentsForLineno{equation}%
\patchBothAmsMathEnvironmentsForLineno{align}%
\patchBothAmsMathEnvironmentsForLineno{flalign}%
\patchBothAmsMathEnvironmentsForLineno{alignat}%
\patchBothAmsMathEnvironmentsForLineno{gather}%
\patchBothAmsMathEnvironmentsForLineno{multline}%
\patchBothAmsMathEnvironmentsForLineno{eqnarray}%
}

\usepackage[pdftex,
            pdfauthor={\paperauthors},
            pdftitle={\paperasciititle},
            pdfkeywords={\paperkeywords}]{hyperref}
\usepackage{hyperxmp}
\hypersetup{
    pdfcopyright={Copyright (C) \papercopyright},
    pdflicenseurl={\paperlicenceurl}
}

\usepackage[colorinlistoftodos,textsize=scriptsize]{todonotes}

\usepackage[bottom,flushmargin,hang,multiple]{footmisc}

\usepackage[all]{hypcap} %

\usepackage{xspace}
\usepackage{upgreek}

\def\lhcb   {\mbox{LHCb}\xspace}

\def\MagUp {\mbox{\em Mag\kern -0.05em Up}\xspace}

\ifthenelse{\boolean{uprightparticles}}%
{

 \def\Ppi         {\ensuremath{\uppi}\xspace}

 \def\Pphi        {\ensuremath{\upphi}\xspace}

 \def\PDelta      {\ensuremath{\Delta}\xspace}
 \def\PXi         {\ensuremath{\Xi}\xspace}
 \def\PLambda     {\ensuremath{\Lambda}\xspace}
 \def\PSigma      {\ensuremath{\Sigma}\xspace}
 \def\POmega      {\ensuremath{\Omega}\xspace}
 \def\PUpsilon    {\ensuremath{\Upsilon}\xspace}
 \let\oldPi\Pi
 \def\PPi         {\ensuremath{\oldPi}\xspace}

 \def\PB      {\ensuremath{\mathrm{B}}\xspace}
 \def\PD      {\ensuremath{\mathrm{D}}\xspace}

 \def\PK      {\ensuremath{\mathrm{K}}\xspace}

 \def\Pb      {\ensuremath{\mathrm{b}}\xspace}
 \def\Pc      {\ensuremath{\mathrm{c}}\xspace}

 \def\Pp      {\ensuremath{\mathrm{p}}\xspace}
 
 \def\Ps      {\ensuremath{\mathrm{s}}\xspace}

 \def\thebaroffset{0.0em}
}
{

 \def\Ppi         {\ensuremath{\pi}\xspace}

 \def\Pphi        {\ensuremath{\phi}\xspace}

 \mathchardef\PDelta="7101
 \mathchardef\PXi="7104
 \mathchardef\PLambda="7103
 \mathchardef\PSigma="7106
 \mathchardef\POmega="710A
 \mathchardef\PUpsilon="7107
 \mathchardef\PPi="7105
 \def\PB      {\ensuremath{B}\xspace}
 \def\PD      {\ensuremath{D}\xspace}

 \def\PK      {\ensuremath{K}\xspace}

 \def\Pb      {\ensuremath{b}\xspace}
 \def\Pc      {\ensuremath{c}\xspace}

 \def\Pp      {\ensuremath{p}\xspace}
 
 \def\Ps      {\ensuremath{s}\xspace}

 \def\thebaroffset{0.18em}
}
\newcommand{\offsetoverline}[2][\thebaroffset]{\kern #1\overline{\kern -#1 #2}}%

\makeatletter
\ifcase \@ptsize \relax%
  \newcommand{\miniscule}{\@setfontsize\miniscule{4}{5}}%
\or%
  \newcommand{\miniscule}{\@setfontsize\miniscule{5}{6}}%
\or%
  \newcommand{\miniscule}{\@setfontsize\miniscule{5}{6}}%
\fi
\makeatother

\DeclareRobustCommand{\optbar}[1]{\shortstack{{\miniscule (\rule[.5ex]{1.25em}{.18mm})}
  \\ [-.7ex] $#1$}}

\def\squark    {{\ensuremath{\Ps}}\xspace}
\def\squarkbar {{\ensuremath{\overline \squark}}\xspace}

\def\cquark    {{\ensuremath{\Pc}}\xspace}

\def\bquark    {{\ensuremath{\Pb}}\xspace}
\def\bquarkbar {{\ensuremath{\overline \bquark}}\xspace}

\def\pion   {{\ensuremath{\Ppi}}\xspace}

\def\pip    {{\ensuremath{\pion^+}}\xspace}
\def\pim    {{\ensuremath{\pion^-}}\xspace}

\def\kaon    {{\ensuremath{\PK}}\xspace}
\def\Kbar    {{\ensuremath{\offsetoverline{\PK}}}\xspace}

\def\KorKbar {\kern \thebaroffset\optbar{\kern -\thebaroffset \PK}{}\xspace}

\def\Kp      {{\ensuremath{\kaon^+}}\xspace}
\def\Km      {{\ensuremath{\kaon^-}}\xspace}

\def\KS      {{\ensuremath{\kaon^0_{\mathrm{S}}}}\xspace}

\def\Kstarzb {{\ensuremath{\Kbar{}^{*0}}}\xspace}
\def\Kstar   {{\ensuremath{\kaon^*}}\xspace}

\newcommand{\phiz}{\ensuremath{\Pphi}\xspace}

\def\D       {{\ensuremath{\PD}}\xspace}

\def\DorDbar {\kern \thebaroffset\optbar{\kern -\thebaroffset \PD}\xspace}
\def\Dz      {{\ensuremath{\D^0}}\xspace}

\def\Dp      {{\ensuremath{\D^+}}\xspace}
\def\Dm      {{\ensuremath{\D^-}}\xspace}

\def\DpDm    {\ensuremath{\Dp {\kern -0.16em \Dm}}\xspace}

\def\B       {{\ensuremath{\PB}}\xspace}

\def\BorBbar {\kern \thebaroffset\optbar{\kern -\thebaroffset \PB}\xspace}

\def\Bd      {{\ensuremath{\B^0}}\xspace}

\def\BdorBdbar {\kern \thebaroffset\optbar{\kern -\thebaroffset \Bd}\xspace}

\def\Bs      {{\ensuremath{\B^0_\squark}}\xspace}

\def\BsorBsbar {\kern \thebaroffset\optbar{\kern -\thebaroffset \Bs}\xspace}

\def\Y#1S{\ensuremath{\PUpsilon{(#1S)}}\xspace}

\def\proton      {{\ensuremath{\Pp}}\xspace}

\def\Lz          {{\ensuremath{\PLambda}}\xspace}

\def\LorLbar     {\kern \thebaroffset\optbar{\kern -\thebaroffset \PLambda}\xspace}

\def\Xires       {{\ensuremath{\PXi}}\xspace}

\def\Lb           {{\ensuremath{\Lz^0_\bquark}}\xspace}

\newcommand{\decay}[2]{\ensuremath{\mathinner{#1\!\to #2}}\xspace}

\def\to                 {\ensuremath{\rightarrow}\xspace}

\def\CP                {{\ensuremath{C\!P}}\xspace}
\def\CPT               {{\ensuremath{C\!PT}}\xspace}
\def\T                 {{\ensuremath{T}}\xspace}

\def\AT#1     {\ensuremath{A_{\mathrm{T}}^{#1}}\xspace}           %

\def\C#1      {\ensuremath{\mathcal{C}_{#1}}\xspace}                       %
\def\Cp#1     {\ensuremath{\mathcal{C}_{#1}^{'}}\xspace}                    %
\def\Ceff#1   {\ensuremath{\mathcal{C}_{#1}^{\mathrm{(eff)}}}\xspace}        %
\def\Cpeff#1  {\ensuremath{\mathcal{C}_{#1}^{'\mathrm{(eff)}}}\xspace}       %
\def\Ope#1    {\ensuremath{\mathcal{O}_{#1}}\xspace}                       %
\def\Opep#1   {\ensuremath{\mathcal{O}_{#1}^{'}}\xspace}                    %

\newcommand{\aunit}[1]{\ensuremath{\text{\,#1}}}

\newcommand{\tev}{\aunit{Te\kern -0.1em V}\xspace}
\newcommand{\gev}{\aunit{Ge\kern -0.1em V}\xspace}
\newcommand{\mev}{\aunit{Me\kern -0.1em V}\xspace}
\newcommand{\kev}{\aunit{ke\kern -0.1em V}\xspace}
\newcommand{\ev}{\aunit{e\kern -0.1em V}\xspace}

\newcommand{\mevc}{\ensuremath{\aunit{Me\kern -0.1em V\!/}c}\xspace}
\newcommand{\gevc}{\ensuremath{\aunit{Ge\kern -0.1em V\!/}c}\xspace}
\newcommand{\mevcc}{\ensuremath{\aunit{Me\kern -0.1em V\!/}c^2}\xspace}
\newcommand{\gevcc}{\ensuremath{\aunit{Ge\kern -0.1em V\!/}c^2}\xspace}
\newcommand{\gevgevcc}{\ensuremath{\gev^2\!/c^2}\xspace} %

\def\fb   {\ensuremath{\aunit{fb}}\xspace}
\def\invfb   {\ensuremath{\fb^{-1}}\xspace}

\def\ps   {\ensuremath{\aunit{ps}}\xspace}

\newcommand{\stat}{\aunit{(stat)}\xspace}
\newcommand{\syst}{\aunit{(syst)}\xspace}

\def\gsim{{~\raise.15em\hbox{$>$}\kern-.85em
          \lower.35em\hbox{$\sim$}~}\xspace}
\def\lsim{{~\raise.15em\hbox{$<$}\kern-.85em
          \lower.35em\hbox{$\sim$}~}\xspace}

\def\sPlot{\mbox{\em sPlot}\xspace}

\def\sqs   {\ensuremath{\protect\sqrt{s}}\xspace}

\def\pt         {\ensuremath{p_{\mathrm{T}}}\xspace}

\def\rad{\aunit{rad}\xspace}

\def\evtgen     {\mbox{\textsc{EvtGen}}\xspace}

\def\geant      {\mbox{\textsc{Geant4}}\xspace}

\def\photos     {\mbox{\textsc{Photos}}\xspace}

\def\pythia     {\mbox{\textsc{Pythia}}\xspace}

\def\tell1  {TELL1\xspace}
\def\ukl1   {UKL1\xspace}

\newcommand{\lhcborcid}[1]{\href{https://orcid.org/#1}{\hspace*{0.1em}\raisebox{-0.45ex}{\includegraphics[width=1em]{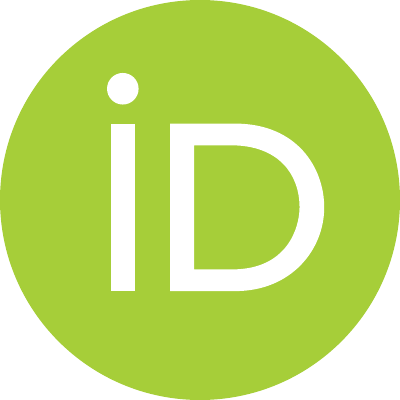}}}}

\hypersetup{
  colorlinks   = true, %
  urlcolor     = blue, %
  linkcolor    = blue, %
  citecolor    = red   %
}

\ifEnableSectionTOCLinks
    \usepackage[explicit]{titlesec} %

    \let\oldcontentsline\contentsline
    \renewcommand

    \titleformat{\section}{\normalfont\Large\bf}{\hyperlink{tocsection.\thesection}{{\thesection} \parbox[t]{\dimexpr\textwidth-1pc}{#1}}}{1pc}{}

    \titleformat{\subsection}{\normalfont\bf}{\hyperlink{tocsubsection.\thesubsection}{{\thesubsection} \parbox[t]{\dimexpr\textwidth-1pc}{#1}}}{1pc}{}

    \titleformat{name=\section,numberless}[display]{}{}{0pt}{\normalfont\Huge\bfseries #1}
\fi

\usepackage{cite} %
\usepackage{mciteplus}
\makeatletter
\g@addto@macro\bfseries{\boldmath}
\makeatother
\usepackage{longtable} %

\begin{document}

\renewcommand{\thefootnote}{\fnsymbol{footnote}}
\setcounter{footnote}{1}

\begin{titlepage}
\pagenumbering{roman}

\vspace*{-1.5cm}
\centerline{\large EUROPEAN ORGANIZATION FOR NUCLEAR RESEARCH (CERN)}
\vspace*{1.5cm}
\noindent
\begin{tabular*}{\linewidth}{lc@{\extracolsep{\fill}}r@{\extracolsep{0pt}}}
\vspace*{-1.5cm}\mbox{\!\!\!\includegraphics[width=.14\textwidth]{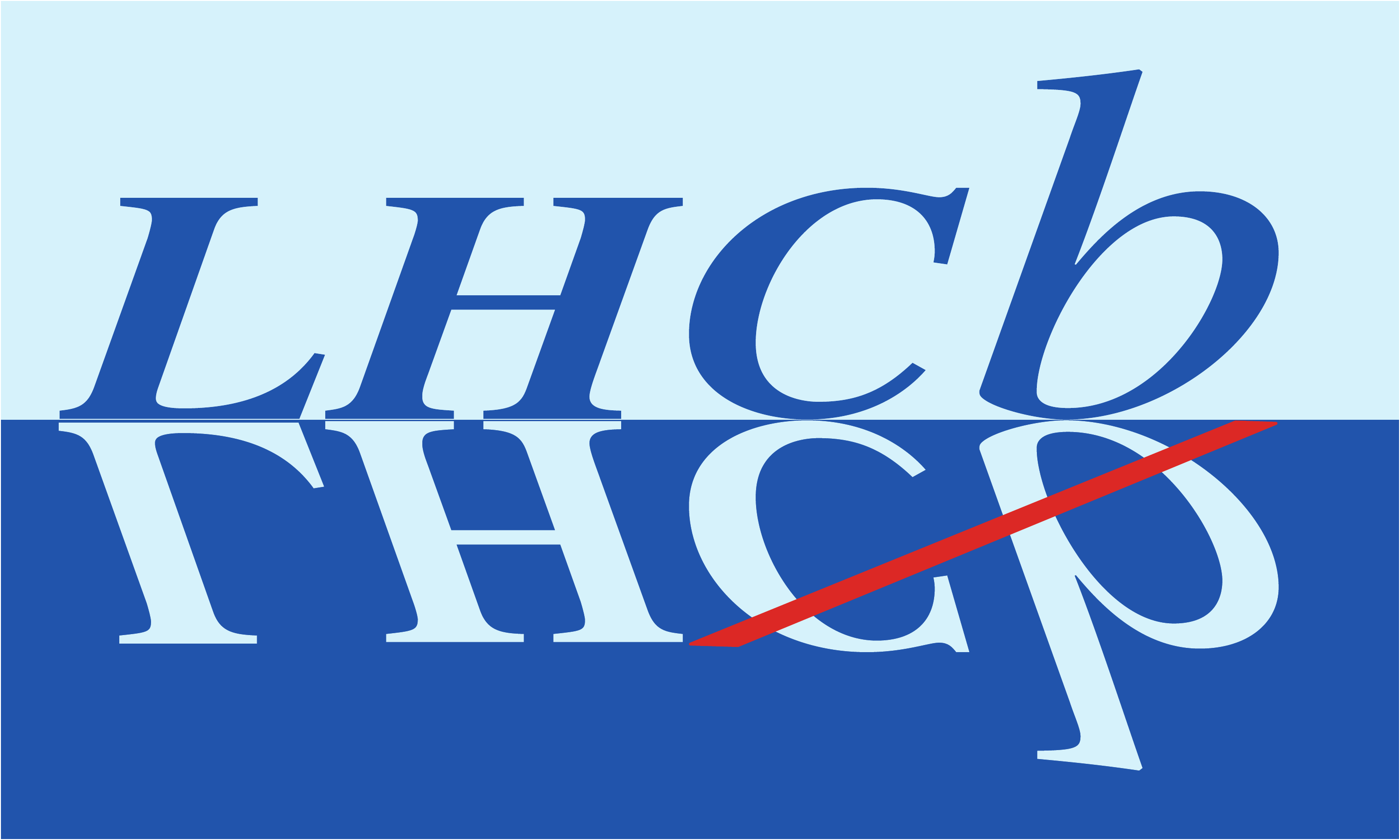}} & &%
\\
 & & CERN-EP-2026-328 \\  %
 & & LHCb-PAPER-2026-055 \\  %
 & & December 21,2026 \\ %
 & & \\
\end{tabular*}

\vspace*{4.0cm}

{\normalfont\bfseries\boldmath\huge
\begin{center}
  \papertitle
\end{center}
}

\vspace*{2.0cm}

\begin{center}
\paperauthors\footnote{Authors are listed at the end of this paper.}
\end{center}

\vspace{\fill}

\begin{abstract}
  \noindent
  Using a dataset corresponding to an integrated luminosity of
  $4.4\,\textrm{fb}^{-1}$, collected in proton-proton collisions
  during 2024 with the upgraded LHCb detector, the triple-product asymmetries in the decay $\B_s^0 \rightarrow \phi \phi$ are measured to be

\begin{center}
\begin{tabular}{l@{$~=~$}r@{$\,\,\pm\,$}r@{$\,\,\pm\,$}l}
$A_U$ & 0.0056 & 0.0054\stat & 0.0024\syst,  \\
$A_V$ & 0.0038&  0.0054\stat & 0.0024\syst.
\end{tabular}
\end{center}
These results are consistent with the Standard Model expectation of negligible $\CP$ violation in this decay and improve the precision by a factor of two with respect to previous measurements.
\end{abstract}

\vspace*{2.0cm}

\begin{center}
 Submitted to JHEP

\end{center}

\vspace{\fill}

{\footnotesize
\centerline{\copyright~\papercopyright. \href{\paperlicenceurl}{\paperlicence}.}}
\vspace*{2mm}

\end{titlepage}

\newpage
\setcounter{page}{2}
\mbox{~}

\renewcommand{\thefootnote}{\arabic{footnote}}
\setcounter{footnote}{0}

\cleardoublepage

\pagestyle{plain} %
\setcounter{page}{1}
\pagenumbering{arabic}

\section{Introduction}
\label{sec:Introduction}
\begin{figure}[b]
\includegraphics[width=0.480\linewidth]{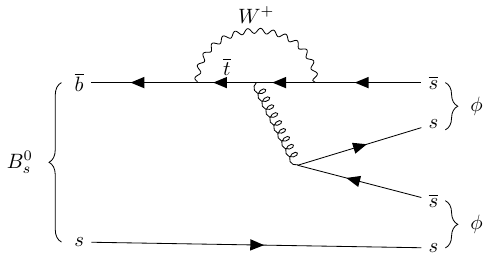}
\centering
\caption{\label{fig:feynman} Gluonic penguin contribution to the \decay{\Bs}{\phi\phi} decay.}
\end{figure}

In the Standard Model (SM), the
\decay{\Bs}{\phi\phi}
decay proceeds predominantly through a gluonic
\mbox{\decay{\bquarkbar}{ \squarkbar \squark \squarkbar}} penguin process, as shown in Fig.~\ref{fig:feynman}, and is consequently highly suppressed. The structure of the  Cabibbo--Kobayashi--Maskawa (CKM) matrix~\cite{Kobayashi:1973fv}, which describes quark mixing in the SM, implies that negligible $\CP$ violation is expected in this decay. This makes the \decay{\Bs}{\phi\phi} decay a golden mode to search for physics beyond the SM~\cite{Raidal:2002ph,Beneke:2006hg,Zhang:2000ic,Datta:2012ky,Bhattacharya:2013sga,Kapoor:2023txh}. Experimentally, the determination of the $\CP$-violating phase, $\phi^{\squarkbar \squark \squarkbar}_{\squark}$, requires a flavour-tagged time-dependent angular analysis. Such a measurement has been done by the LHCb collaboration using data collected during Runs 1 and 2 of the LHC~\cite{LHCb-PAPER-2023-001} giving $\phi^{\squarkbar \squark \squarkbar}_{\squark} = -0.074 \pm 0.069 \rad $, consistent with the SM prediction that $\phi^{\squarkbar \squark \squarkbar}_{\squark}$ is close to zero~\cite{Datta:2012ky}.

\begin{figure}[t]
\setlength{\unitlength}{1mm}
  \centering
  \begin{picture}(140,60) %
    \put(0,-1){
      \includegraphics*[width=140mm,%
      ]{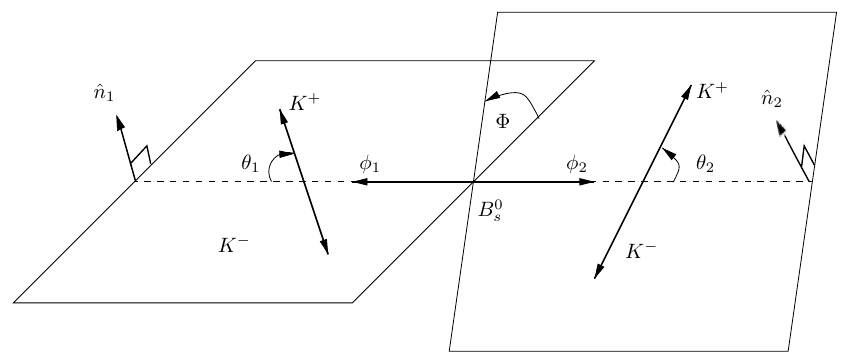}
    }
 \end{picture}
  \caption { \small
    Decay angles for the $\decay{\Bs}{\phi\phi}$ decay, where the $\Kp$ momentum in the $\phi_{1,2}$ rest frame,
    and the parent $\phi_{1,2}$ momentum in the rest frame of the \Bs meson span the two $\phi$ meson decay planes,
    $\theta_{1,2}$ is the angle between the $\Kp$ track momentum in the $\phi_{1,2}$ meson rest frame and
    the parent $\phi_{1,2}$ momentum in the \Bs rest frame, $\Phi$ is the angle between the two $\phi$ meson
    decay planes and $\hat{n}_{1,2}$ is the unit vector normal to the decay plane of the $\phi_{1,2}$ meson.
  }
  \label{decay_angles}
\end{figure}

An alternative approach to probe $\CP$ violation is to study the decay-time integrated triple-product asymmetries~\cite{Valencia:1988it,Datta:2003mj,Gronau:2011cf}. Nonzero values of these quantities can
be due to either $\T$-violation (true asymmetries) or final-state interactions (fake asymmetries). Assuming $\CPT$ conservation, the first case implies that $\CP$ is violated. In the $\decay{\Bs}{\phi\phi}$ decay with each $\phi$ meson decaying to $\Kp\Km$, there are two true triple-product observables~\cite{Gronau:2011cf} that depend on the decay angles shown in Fig.~\ref{decay_angles}.
The angle $\theta_{1,2}$  is  the angle between the $\Kp$ track momentum in the $\phi_{1,2}$ meson rest frame and the parent $\phi_{1,2}$ momentum in the \Bs rest frame, and $\Phi$ is the angle between the two $\phi$ mesons.
The two $T$-odd triple-product observables are denoted as $U \equiv \sin (2 \Phi)/2$ and $V \equiv \pm \sin(\Phi)$,
where the sign of the $T$-even quantity $\cos(\theta_1) \cos (\theta_2)$ is taken as the sign of $V$:
\begin{eqnarray}
\sin (2\Phi)/2 &=& (\hat{n}_{1} \cdot \hat{n}_{2})(\hat{n}_{1} \times \hat{n}_{2}) \cdot \hat{p}_{1} \, ,  \\
\sin (\Phi) &=& (\hat{n}_{1} \times \hat{n}_{2}) \cdot \hat{p}_{1} \, ,
\end{eqnarray}
where $\hat{n}_{i}$ ($i = 1,2$) is a unit vector perpendicular to the $\phi_i$ meson decay
plane, and $\hat{p}_{1}$ is the unit vector along the momentum of the $\phi_1$ meson in the $\Bs$ rest frame.
The ordering of the two $\phi$ mesons is assigned randomly. The asymmetry, $A_U$, is defined as
\begin{equation}
A_U \equiv \frac{N_+ - N_-}{N_+ + N_-} \, ,
\label{eq:au}
\end{equation}
where $N_+\ (N_-)$ is the number of decays with $U > 0 \ (U < 0)$.
Similarly, $A_V$ is defined as
\begin{align}
A_V \equiv \frac{M_+ - M_-}{M_+ + M_-} \, ,
\label{eq:av}
\end{align}
where $M_+\ (M_-)$ is the number of decays with $V > 0\ (V < 0)$. Therefore, the determination of the triple-product asymmetries is a counting experiment, which is relatively insensitive to the decay time and angular acceptance of the detector. Observation of a significant asymmetry would be an unambiguous signal for the effects of physics beyond the SM~\cite{Gronau:2011cf, Datta:2003mj}. The triple-product asymmetries in $\Bs\to\phi\phi$ decays were last measured by the \lhcb collaboration using a sample of proton-proton ($\proton\proton$) collision data corresponding to an integrated luminosity of $5.0\invfb$ collected at centre-of-mass energies $\sqs = 7\tev$ in 2011, $8\tev$ in 2012, and $13\tev$ in 2015 and 2016~\cite{LHCb-PAPER-2019-019}. In this dataset, around $9000$ signal decays were selected,
and the following results were obtained:
\begin{align*}
A_U &= -0.003 \pm 0.011\stat \pm 0.004\syst,  \\
A_V &= -0.014 \pm 0.011\stat \pm 0.004\syst.
\end{align*}

In this article, a dataset corresponding to an integrated luminosity, determined online, of $4.4\invfb$ collected with the upgraded \lhcb detector~\cite{LHCb-DP-2022-002,LHCb-DP-2026-006} during $\proton\proton$ running at $\sqs = 13.6\tev$ in 2024 is used to determine the triple-product asymmetries. Although the integrated luminosity is smaller than that considered in Ref.~\cite{LHCb-PAPER-2019-019}, the total signal yield is approximately four times higher because of the two times higher $\bquark$-production cross-section at $\sqs = 13.6\tev$  with respect to $\sqs = 7\tev$ and a factor of about three increase in the trigger efficiency, which was enabled by a full software-based trigger implemented in the upgraded LHCb detector~\cite{LHCb-DP-2026-006}. During the 2024 data-taking period, detector commissioning was completed, and the data quality and running conditions varied. The collected data are divided into data blocks defined in Ref.~\cite{LHCb-PAPER-2025-036}. For this analysis, data-blocks D--H, collected at the end of the data-taking period, where the alignment and data quality are best, are used. Table~\ref{tab:blocks} summarises the data-taking conditions for the data blocks together with the observed signal yields from the fits described in Sec.~\ref{sec:fit}.

\begin{table}[tb]
    \centering
      \caption{Running conditions for the 2024 data-taking blocks used in the analysis.
      The magnet polarity is defined in Sec.~\ref{sec:detector}.}
    \begin{tabular}{cccc}
    \multirow{2}{*}{Data block} & Integrated  & \multirow{2}{*}{Magnet polarity} & \multirow{2}{*}{Signal yield} \\
     & luminosity [$\invfb$] & & \\ \hline
    D & 1.2 & Upwards & $9754\pm102$\\
    E & 1.1 & Upwards  & $9692\pm102$  \\
    F & 1.0  & Downwards  & $8217\pm\phantom{0}94$ \\
    G & 0.7 & Downwards  & $5892\pm\phantom{0}79$\\
    H & 0.4 & Upwards &  $3464\pm\phantom{0}61$\\ %
    \end{tabular}
    \label{tab:blocks}
\end{table}

\section{Detector and simulation }
\label{sec:detector}
The \lhcb Run~3 detector~\cite{LHCb-DP-2022-002,LHCb-DP-2026-006} is a single-arm forward spectrometer covering the pseudo\-rapidity range $2<\eta <5$, designed for the study of particles containing a \bquark or \cquark quark. Installed before the start of LHC Run~3 data taking in 2022, it represents a major upgrade of the detector system. The new configuration
was designed to match the performance of the Run~1--2 detector~\cite{LHCb-DP-2014-002,LHCb-DP-2008-001}, while allowing it to operate
at approximately five times the instantaneous luminosity.

The high-precision tracking system consists of a silicon-pixel vertex detector surrounding the $\proton\proton$
interaction region~\cite{LHCb-TDR-013}, a large-area silicon-strip detector~\cite{LHCb-TDR-015} located
upstream of a dipole magnet with a bending power of about
$4{\mathrm{\,T\,m}}$, and three stations of scintillating-fibre detectors~\cite{LHCb-TDR-015}.
The magnet polarity is inverted on a regular basis,
and 62\% (38\%) of the data in this analysis were collected under the configuration with the magnetic field pointing upwards (downwards).
Different types of charged hadrons are distinguished using information
from two ring-imaging Cherenkov (RICH) detectors equipped with  photon detection systems~\cite{LHCb-TDR-014}.
Photons, electrons and hadrons are identified by a calorimeter system consisting of electromagnetic
and hadronic calorimeters~\cite{LHCb-TDR-014}. Muons are identified by a
system composed of alternating layers of iron and multiwire
proportional chambers~\cite{LHCb-DP-2025-007}.

The readout of all LHCb subsystems at the bunch-crossing frequency and the subsequent processing of the data in an all-software trigger~\cite{LHCb-TDR-016, LHCb-TDR-017, LHCb-TDR-018, LHCb-TDR-021, LHCb-DP-2026-007} is a central feature of the upgraded detector, enabling the reconstruction and selection of events in real time. The trigger system is implemented in two stages: a GPU-based inclusive stage (HLT1) focused primarily on charged-particle reconstruction~\cite{LHCb-TDR-021}, followed by a CPU-based stage (HLT2), which performs the physics-analysis-quality reconstruction and selection of physics signatures~\cite{LHCb-TDR-016}. In between these two stages, an alignment and calibration of the detector is performed in near real time and their results are used in the trigger~\cite{LHCb-PROC-2015-011}. When updating alignments and calibrations, which are used in both software stages, the same updates are applied to both stages to maximise their coherence for physics analysis. Events selected by HLT1 are stored to a large disk buffer while waiting for HLT2 to process them. This allows HLT2 to run continuously, both during and outside of data taking, maximising the allowed HLT1 output rate and consequently efficiency. Due to the removal of the hardware trigger present during Run~1 and Run~2 and the new optimised inclusive HLT1 trigger~\cite{Kitouni:2021fkh}, a higher overall reconstruction efficiency is achieved for candidates with low transverse momentum for fully hadronic final-states. The measurement presented in this article also benefits from a series of HLT2 triggers that exclusively select the final-state particles based on their topology. Triggered data further undergo a centralised, offline processing step to deliver physics-analysis-ready data across the entire \lhcb physics programme~\cite{Sprucing, FunTuple}.

Simulation is used to determine selection requirements and to describe the
invariant-mass distribution of the signal candidates.  In the simulation, $pp$ collisions are generated using \pythia~\cite{Sjostrand:2007gs,*Sjostrand:2006za}
with a specific \lhcb configuration~\cite{LHCb-PROC-2010-056}. The decays
of unstable particles
are described by \evtgen~\cite{Lange:2001uf}, in which final-state
radiation is generated using \photos~\cite{davidson2015photos}.
The interaction of the generated particles with the detector, and its
response, are implemented using the \geant
toolkit~\cite{Allison:2006ve, *Agostinelli:2002hh} as described in Ref.~\cite{LHCb-PROC-2011-006}. Corrections based on the data are made to the simulation output to model observed differences with data in tracking and particle identification (PID) efficiency.

\section{Selection}
\label{sec:selection}
Most of the selection procedure occurs in the software trigger. At the HLT1 level, decay topologies containing two tracks with high transverse momentum, which are displaced from a primary vertex and thus consistent with a weak $b$-hadron decay are selected. At the subsequent HLT2 stage, the  \decay{\Bs}{ \phi\phi} decay chain is fully reconstructed. Pairs of oppositely charged hadrons identified as kaons, using information from the RICH detectors, are combined to form $\phi$ meson candidates with good vertex quality. The invariant mass of the kaon pair is required to be within \mbox{$\pm30\mevcc$} of the known $\phi$ meson mass~\cite{PDG2026}, and the product of the two kaon transverse momenta is required to be larger than $1.5\gevgevcc$. The two $\phi$ meson candidates are then combined to form a $\Bs$ candidate with good vertex quality. To reduce the combinatorial background, the decay-time of the $\Bs$ candidate is required to be larger than $0.2\ps$. Candidates with an invariant mass of the four kaons, $m(\Kp\Km\Kp\Km)$, between $4950$ and $5950\mevcc$ and passing these requirements are stored for further analysis.

Offline, a tighter PID requirement is applied to the kaons and the $\phi$-mass requirement is tightened to \mbox{$\pm 15\mevcc$}. The $\Bs$ candidate must have $m(\Kp\Km\Kp\Km)$ between 5150 and $5600\mevcc$ and a decay time that exceeds $0.3\ps$. In addition, the distance of closest approach between two $\phi$ meson candidates is required to be less than 5$\,$mm, and the angle between the momentum of the $\Bs$ candidate and the direction vector between the primary and secondary vertices must be less than $31.6\,\textrm{mrad}$.
To remove background from the decay $\decay{\Lb}{\phi\proton\Km}$,%
\footnote{Charge conjugate processes are implied in this paper.} candidates are vetoed if the invariant mass $m(\Kp\Km\Km p)$, where the misidentified particle is assigned the proton mass, is within \mbox{$\pm50\mevcc$} of the known \mbox{$\Lb$ mass~\cite{PDG2026}} or if one of the tracks passes a tight proton identification criterium.
According to simulation, this requirement removes $70\,\%$ of the $\Lb$ background while retaining  $99\,\%$ of signal candidates.
Background from the decay $\decay{\Bd}{ \phi \Kstar(892)^0}$, with the subsequent decay $\decay{\Kstar(892)^0}{\Kp \pim}$, is reduced to below one percent of the signal yield by the $\phi$-mass window and the PID criteria.  Residual background from these components is considered in the invariant-mass fit described in Sec.~\ref{sec:fit}.

\begin{figure}
    \centering
    \includegraphics[width=0.45\linewidth]{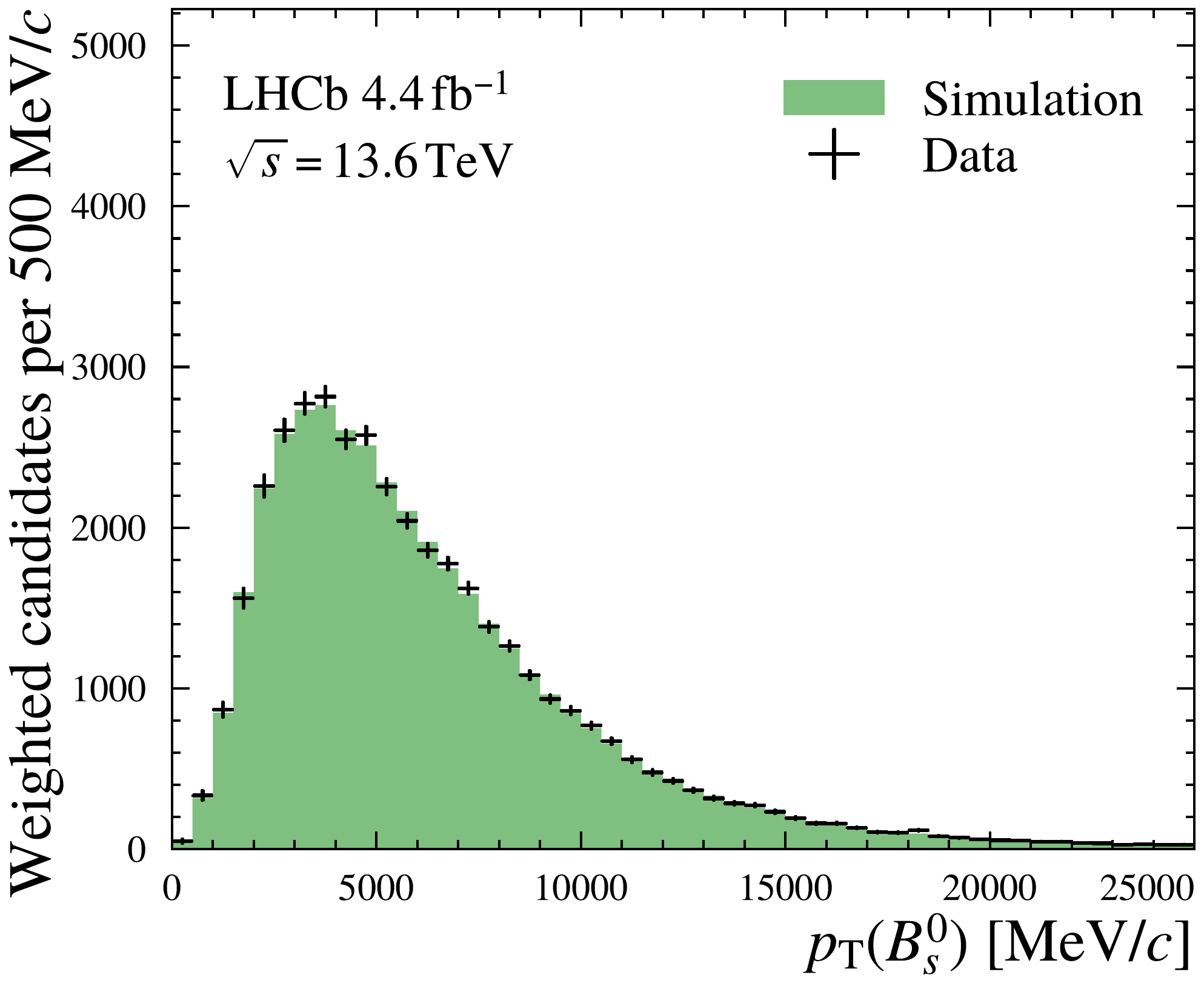}
    \includegraphics[width=0.45\linewidth]{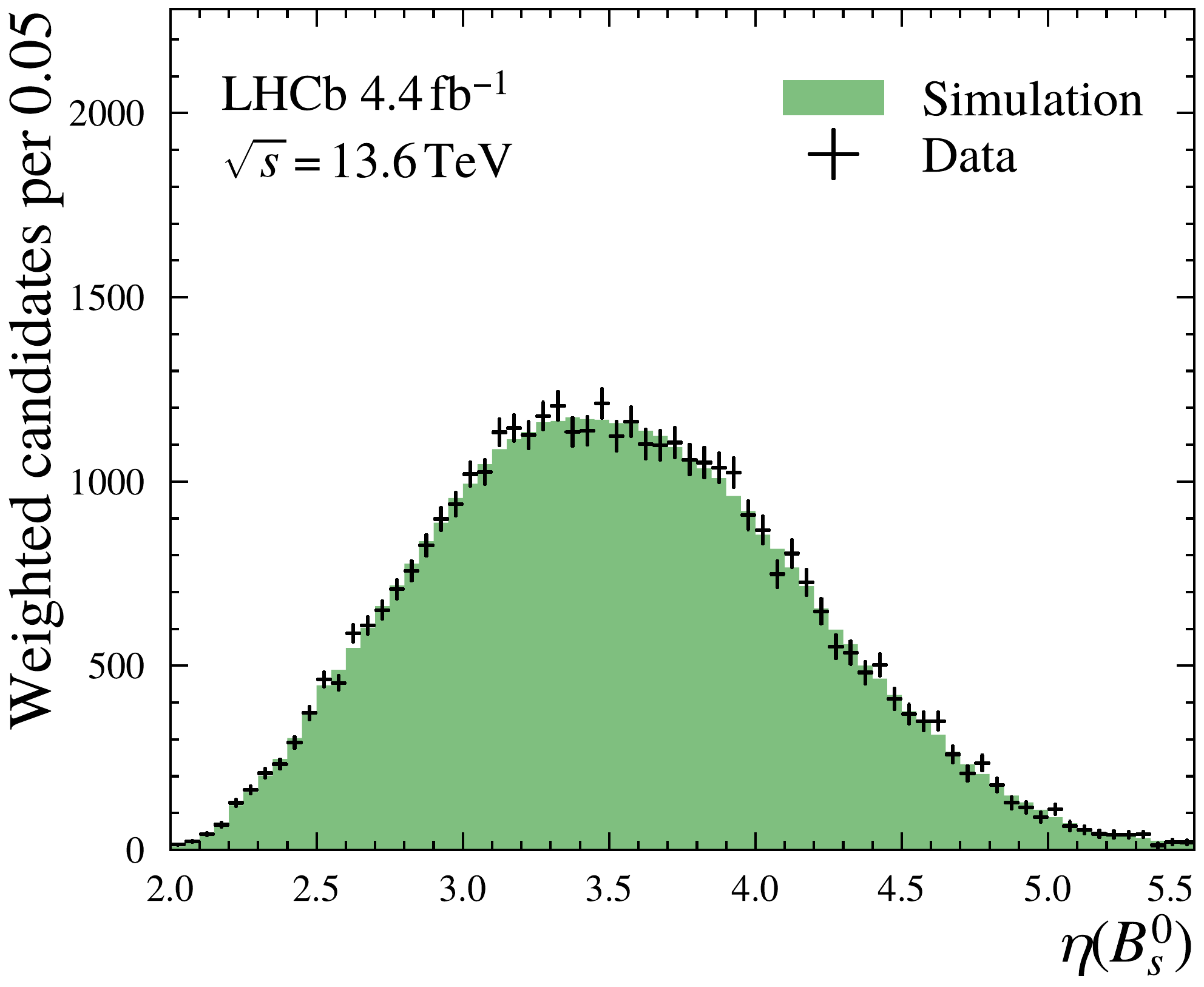}
    \includegraphics[width=0.45\linewidth]{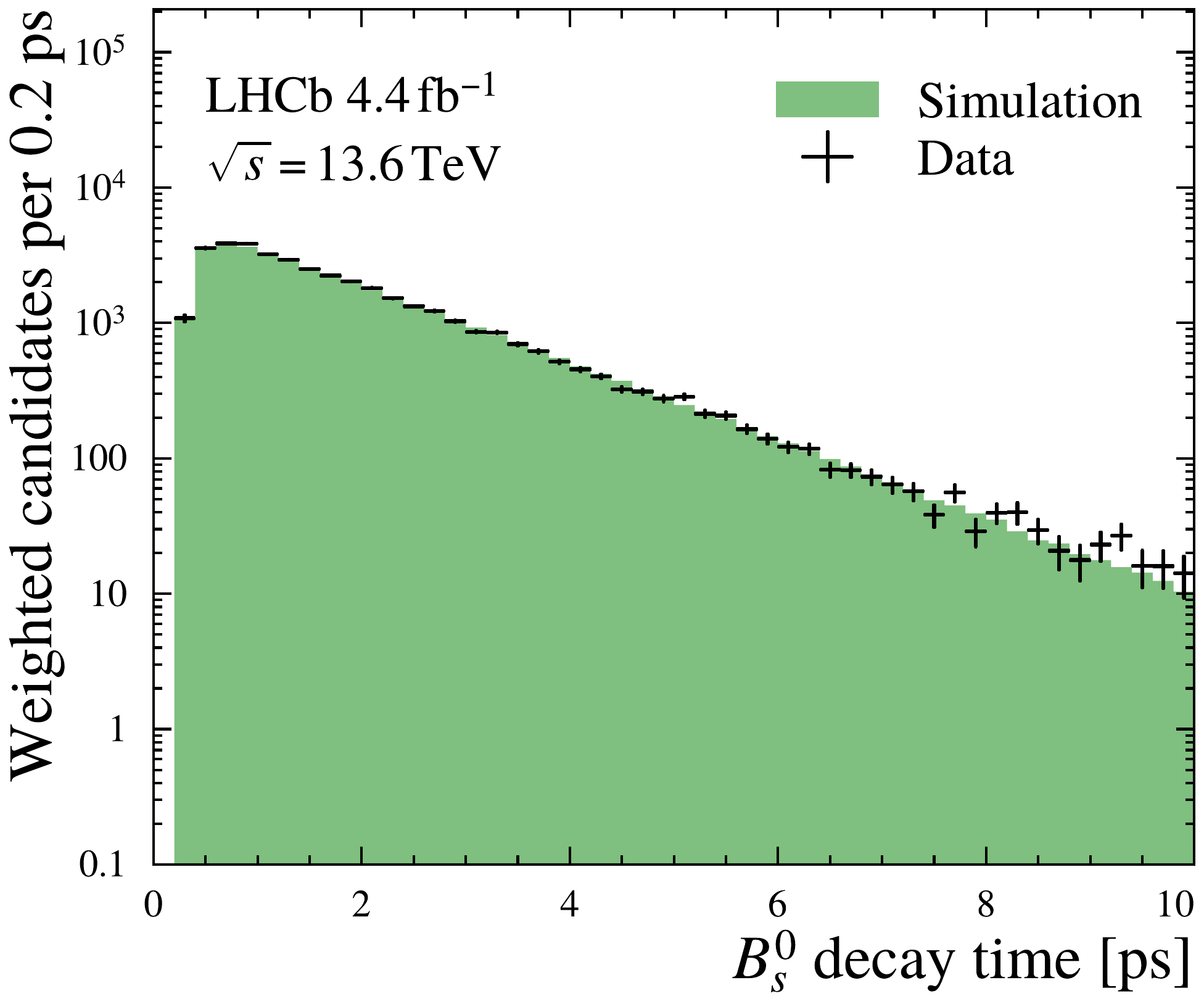}
    \caption{Distributions for background-subtracted data and normalised simulation, summed over all data blocks, are shown for (left) $\pt$, (middle) $\eta$, and (right) decay time of the $\Bs$ candidates. The latter is not used in the weighting procedure.}
    \label{fig:mccomp}
\end{figure}

After these requirements, a clear signal for the $\decay{\Bs}{\phi \phi}$ decay is observed in the four-kaon invariant-mass distribution. The agreement between the kinematic and vertexing variables in the data and simulation is evaluated by fitting the $m(\Kp\Km\Kp\Km)$ distribution and using the \sPlot method~\cite{Pivk:2004ty} to subtract the combinatorial background. Based on these studies, the simulation is weighted using a gradient-boosted decision tree method~\cite{Rogozhnikov:2016bdp} to improve agreement with data. Examples of the agreement between data and simulation after this procedure are shown for the transverse momentum $\pt$, pseudorapidity $\eta$ and decay time of the $\Bs$ candidates in Fig.~\ref{fig:mccomp}.

\begin{figure}
    \centering
    \includegraphics[width=0.45\linewidth]{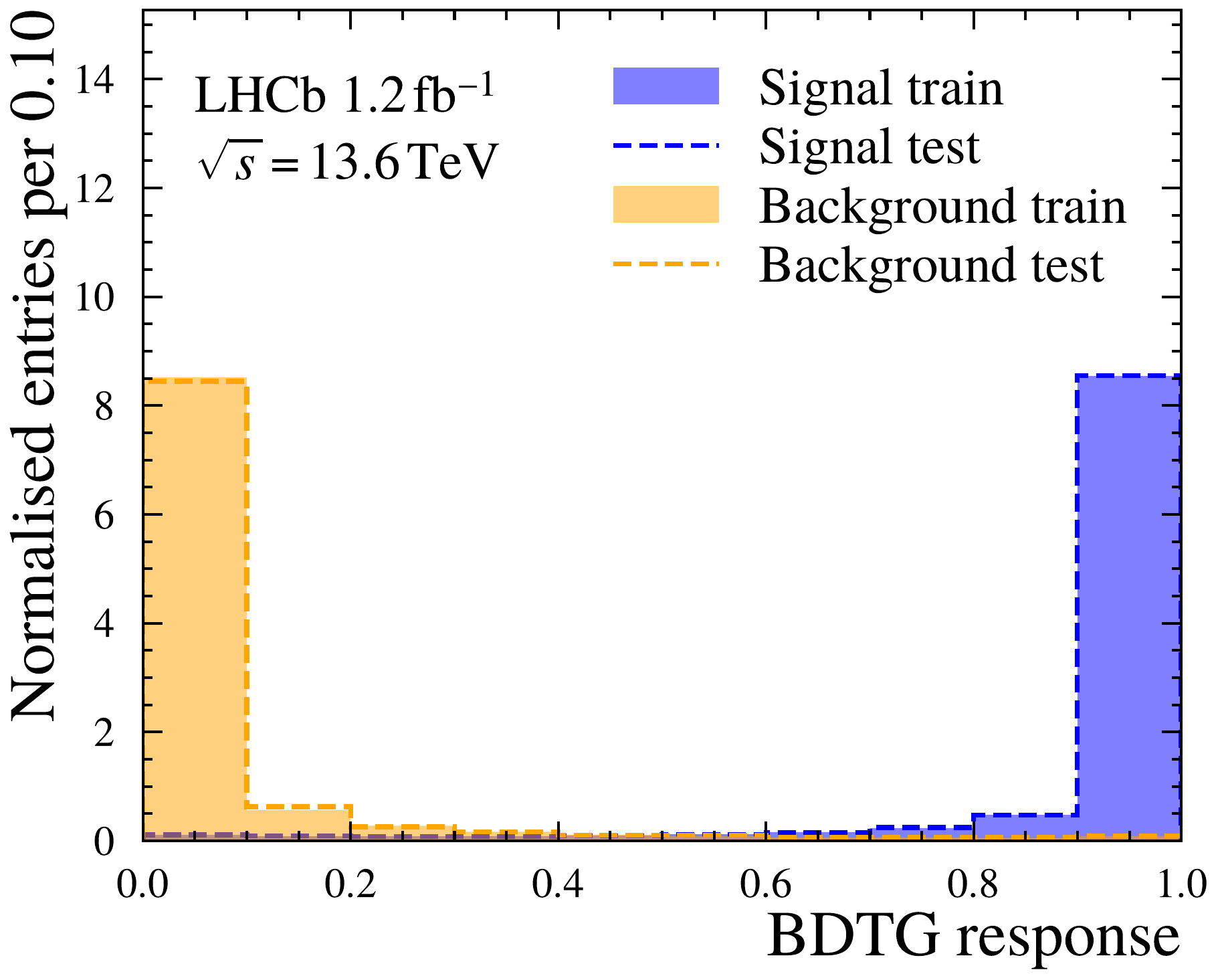}
    \includegraphics[width=0.45\linewidth]{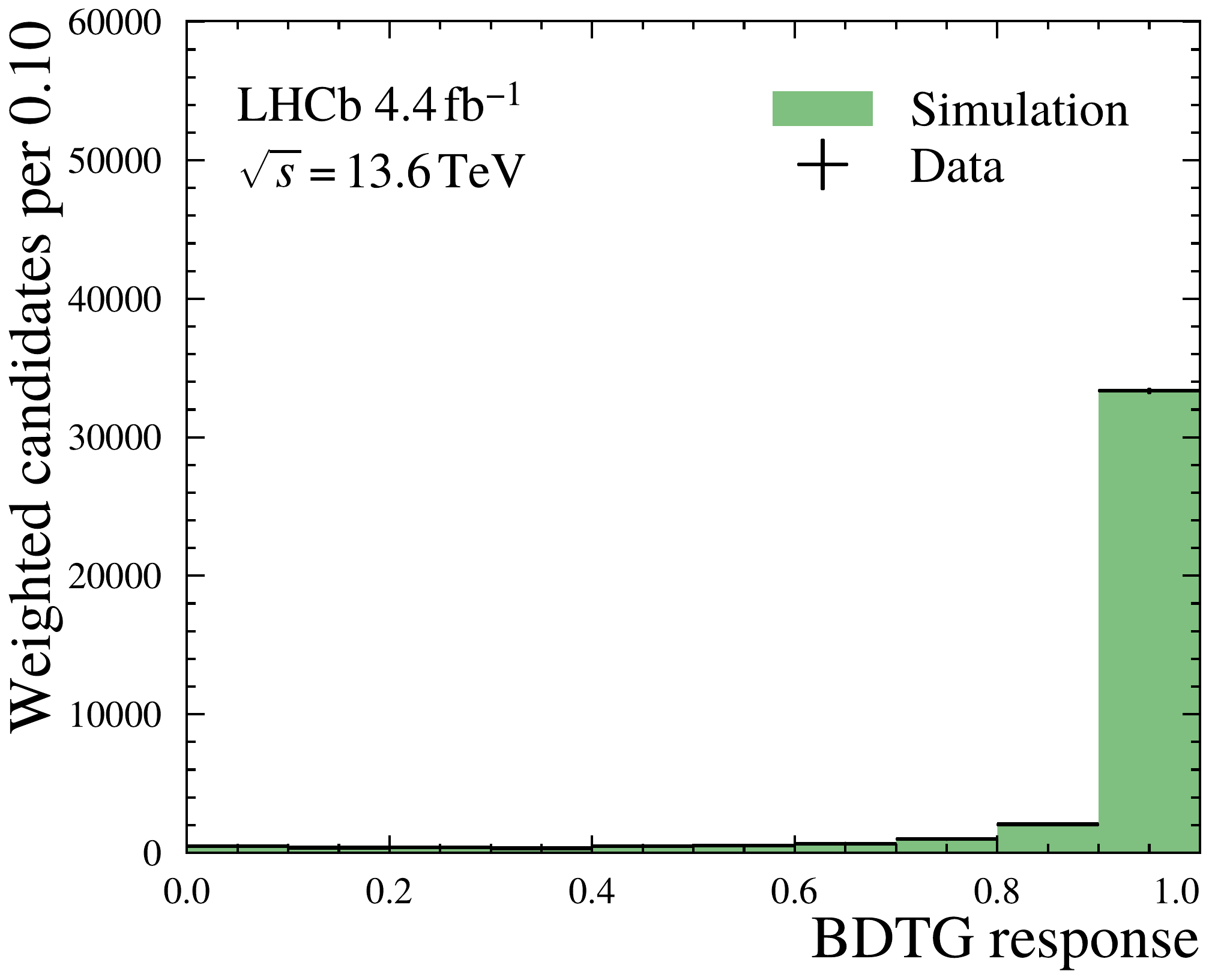}

    \caption{(Left) The BDTG response of the training and testing samples for the signal and background are shown for the example of data-taking block D. (Right) Distributions of the BDTG response of simulation and background-subtracted data
    summed over all data blocks. }
    \label{fig:bdt_response}
\end{figure}

 Further background suppression is achieved using a gradient-boosted decision tree classifier (BDTG) trained using the {\mbox{\textsc{XGBoost}}\xspace} package~\cite{XGBoosting}. A classifier is trained for each data-taking block. For training, the simulated signal decays after weighting and data in the mass sidebands
 (${[4950, 5150]\mevcc}$ and ${[5150, 5600]\mevcc}$)
 are used as signal and background proxies, respectively. Observables that are well described by the simulation, related to the candidate kinematics, vertex quality, and displacement from the primary vertex, are used to discriminate between signal and background. To optimise the requirement on the BDTG score in each data-taking block, the figure of merit $S/\sqrt{S+B}$ is maximised, where $S$ and $B$ are the fitted signal and background yields in the mass range ${[5320, 5410]\, \mevcc}$ passing the BDTG criterion, respectively. The chosen requirement has an efficiency of 95$\,\%$ for the signal while removing 95$\,\%$ of the background. In Fig.~\ref{fig:bdt_response} (left) the
 BDTG response distributions for the training and testing samples in block D are shown and Fig.~\ref{fig:bdt_response} (right) shows the BDTG response for the background-subtracted data and simulated distributions. Together, this  demonstrates that the BDTG performance is robust and that there is no evidence of overtraining.

\begin{figure}[tb]
    \centering
    \includegraphics[width=0.45\linewidth]{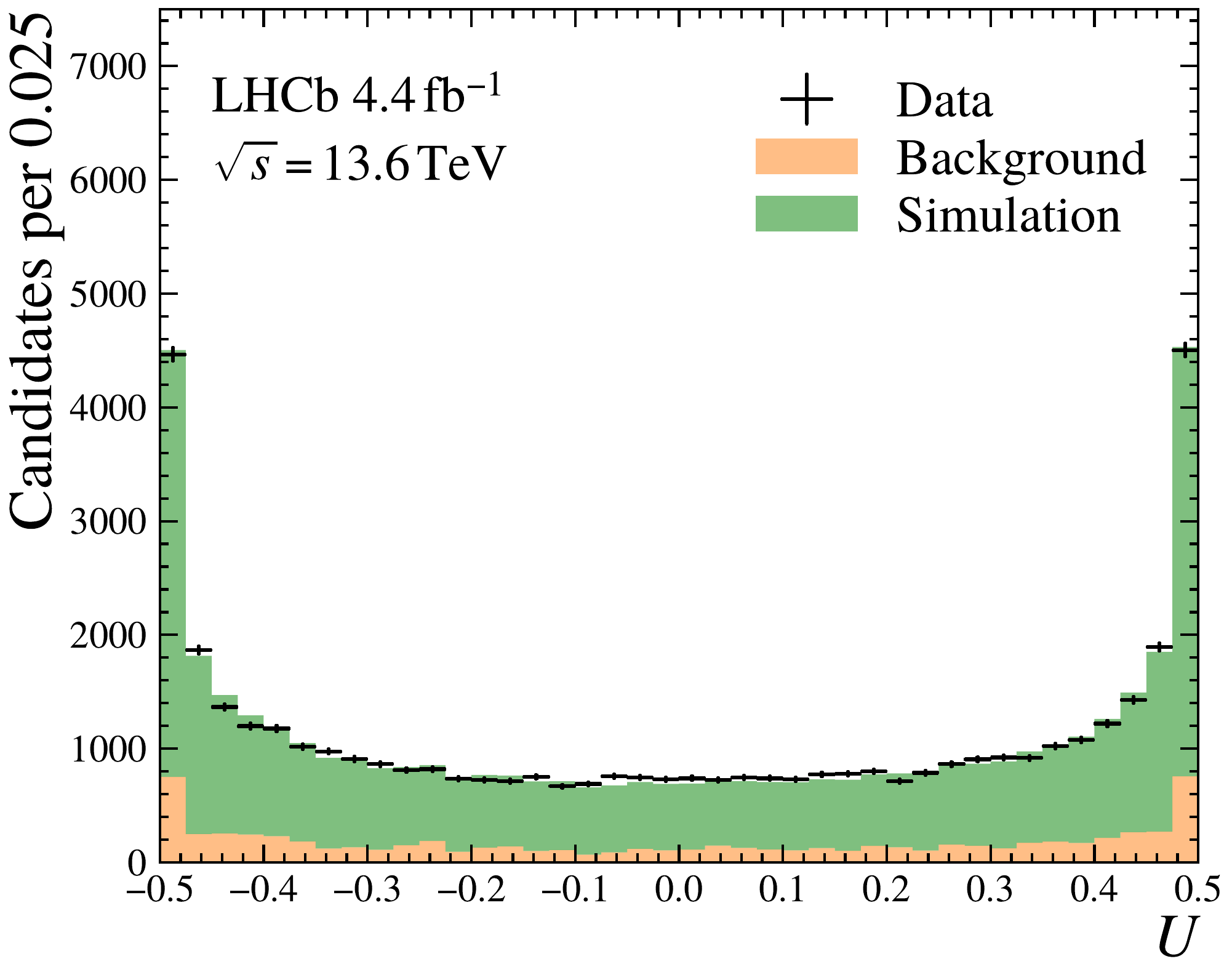}
    \includegraphics[width=0.45\linewidth]{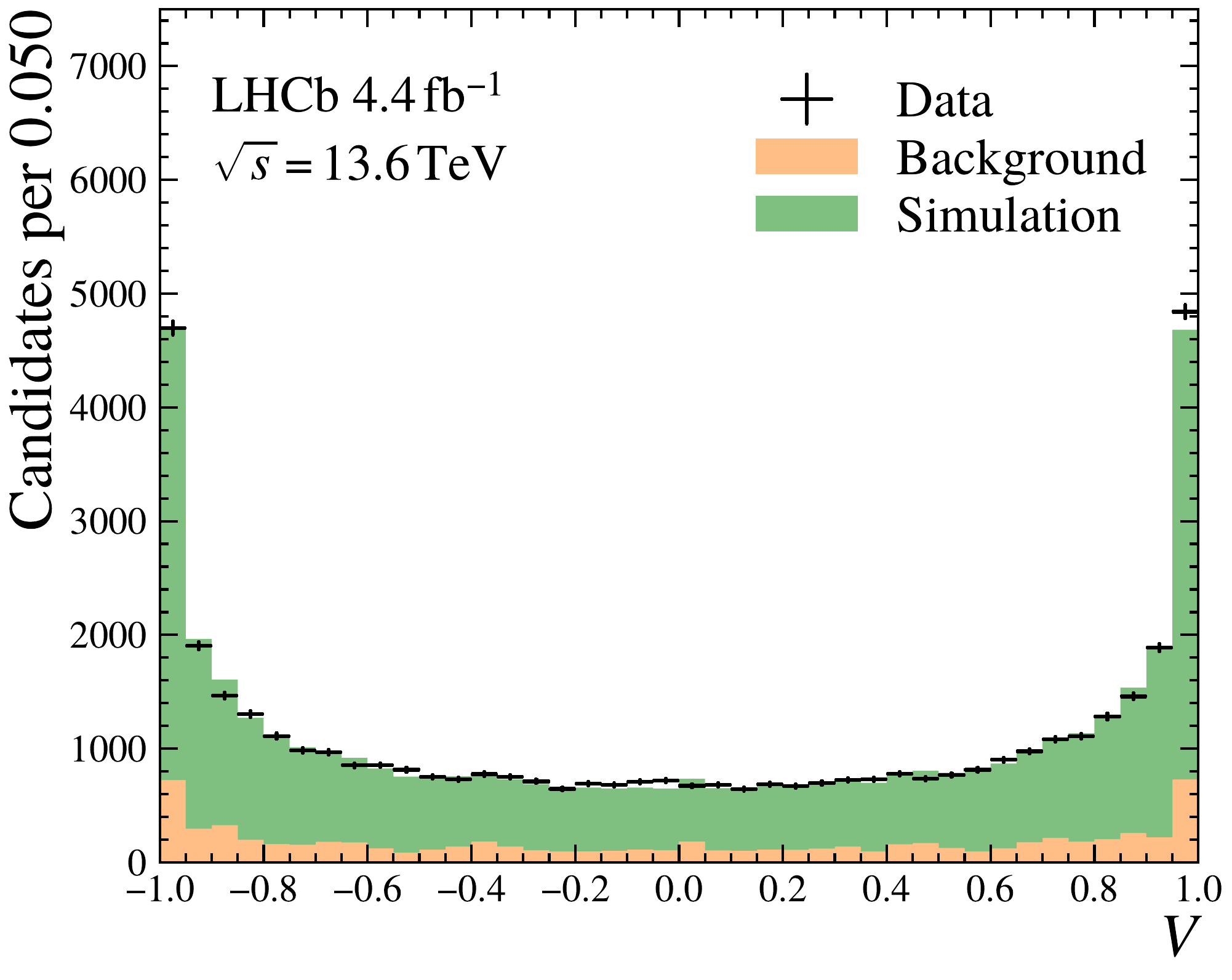}
    \caption{Distributions of the data and simulation stacked on background for the triple products  (left) $U$ and (right) $V$,  summed over all data blocks.}
    \label{fig:UV}
\end{figure}

 After all selection requirements are applied, the rate of multiple candidates per event is $2\,\%$. The narrow width of the $\phi$ meson and the kinematics of the decay imply that there is no ambiguity in pairing the kaons to form $\phi$ candidates. Therefore, if multiple candidates are found in an event only one candidate, chosen at random, is retained for further analysis.
Figure~\ref{fig:UV} shows the data and simulation, stacked on background for the triple-product asymmetries $U$ and $V$. The distributions for both variables show good agreement between data and simulation.

\section{Method}
\label{sec:fit}

To measure the triple-product asymmetries, simultaneous unbinned maximum-likelihood fits are performed on the invariant-mass distributions. The data are divided across the five data blocks and further split into two samples based on the sign of the triple-product observable ($U$ or $V$). Fits are made separately for the $U$ and $V$ observables, with each total likelihood constructed from the sum of the ten corresponding log-likelihoods.
In these fits, the signal four-kaon  mass distribution is modelled with the sum of a double-sided Crystal Ball function~\cite{Skwarnicki:1986xj} and a Gaussian function. In the fit to the data, the mean value of the $\Bs$ peak and an overall scaling factor of the signal width are left free, while the tail parameters are fixed to the values obtained from the simulation. The free parameters of the signal component are shared between the positive and negative triple-product categories within each data-taking block, but are allowed to vary between data-taking blocks to account for differences in the detector alignment. The combinatorial background component is modelled by an exponential function, with the slope parameter allowed to vary independently for each category and data-taking block. The shape of the background components from the  \decay{\Lb}{\phi\Km p} and $\decay{\Bd}{\phi \Kstar(892)^0} $ decays are modelled using Gaussian kernel density estimators \cite{CRANMER2001198} obtained from simulation.

\begin{figure}[tbp]
    \centering
    \includegraphics[width=0.49\linewidth]{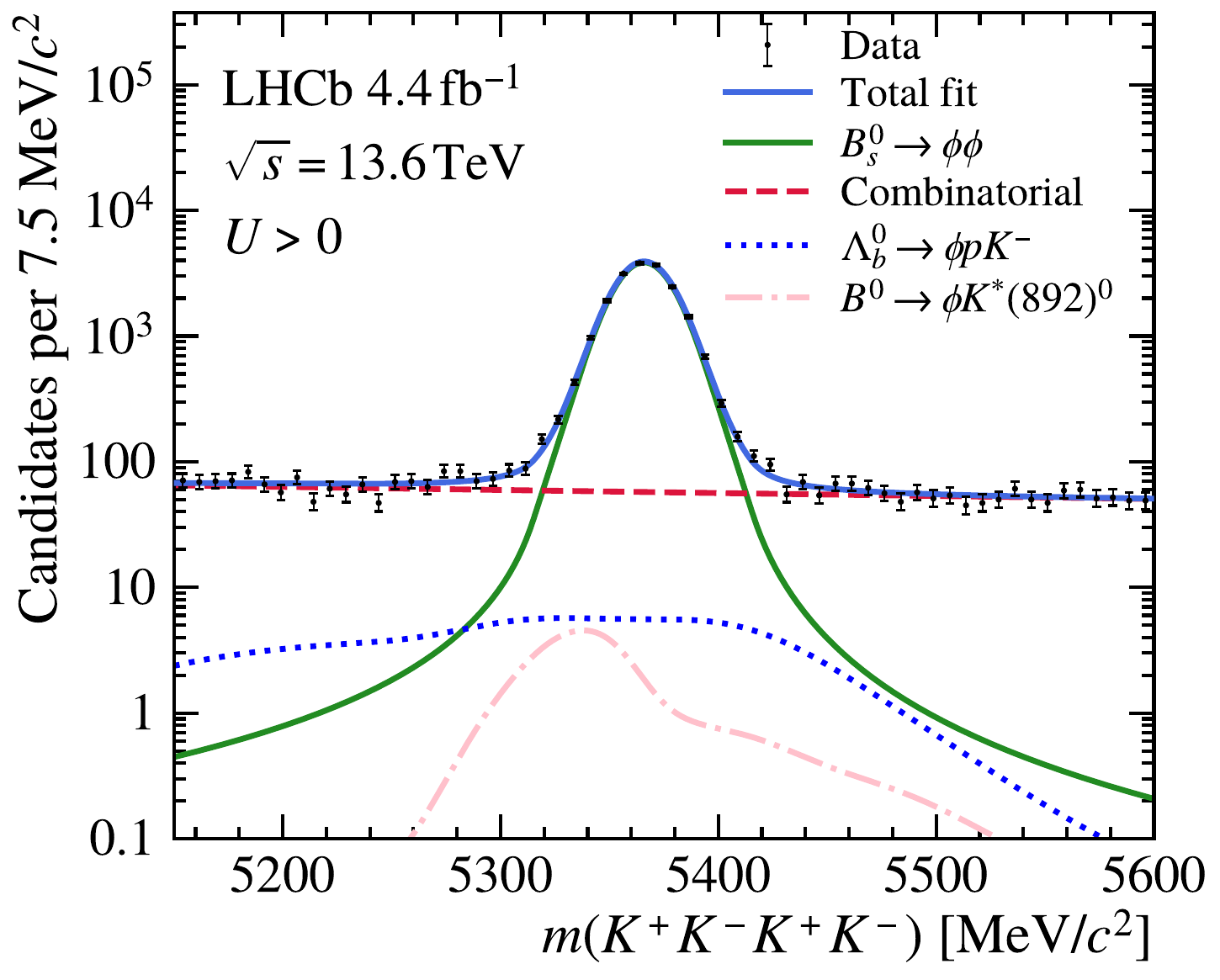}
    \includegraphics[width=0.49\linewidth]{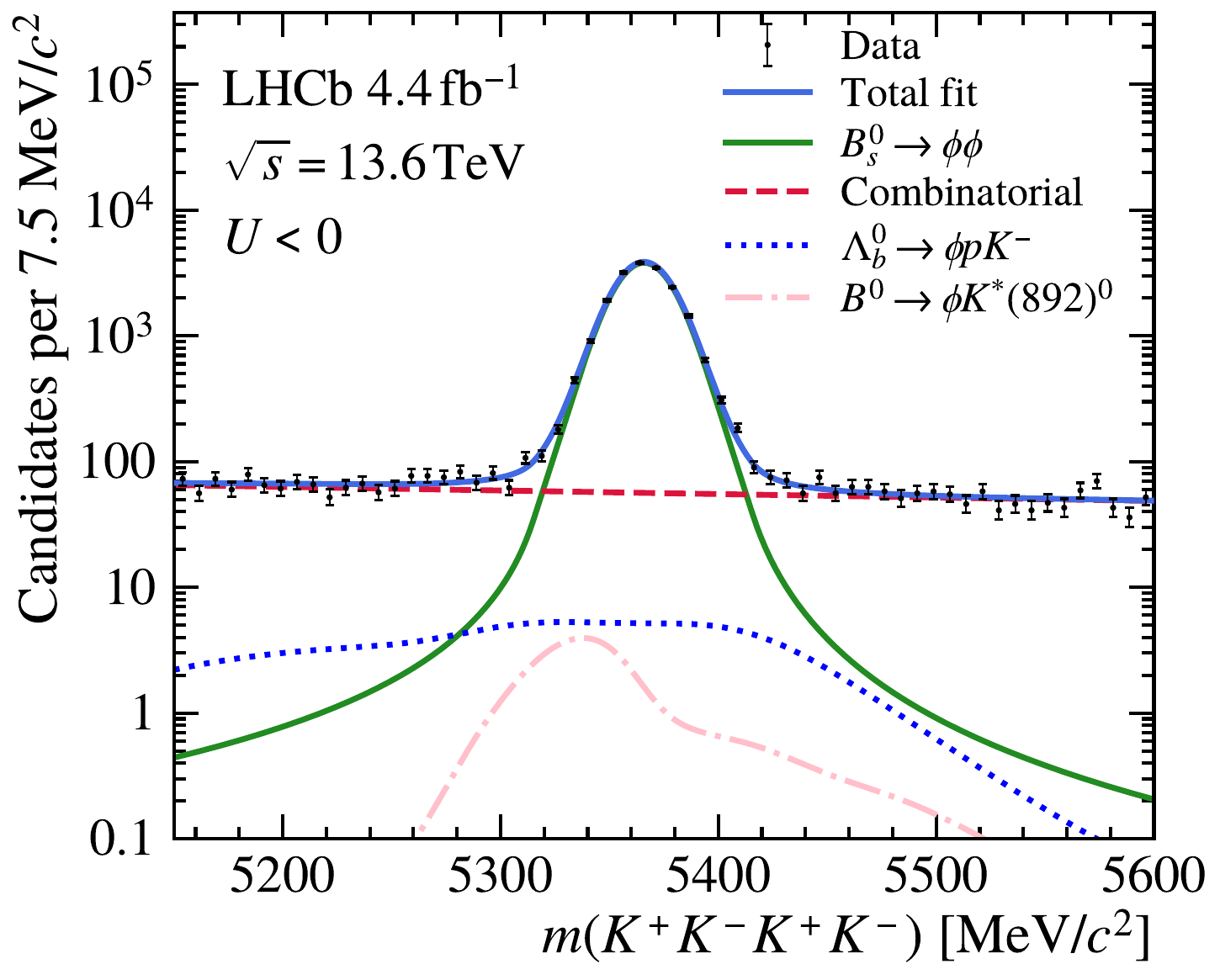}
    \includegraphics[width=0.49\linewidth]{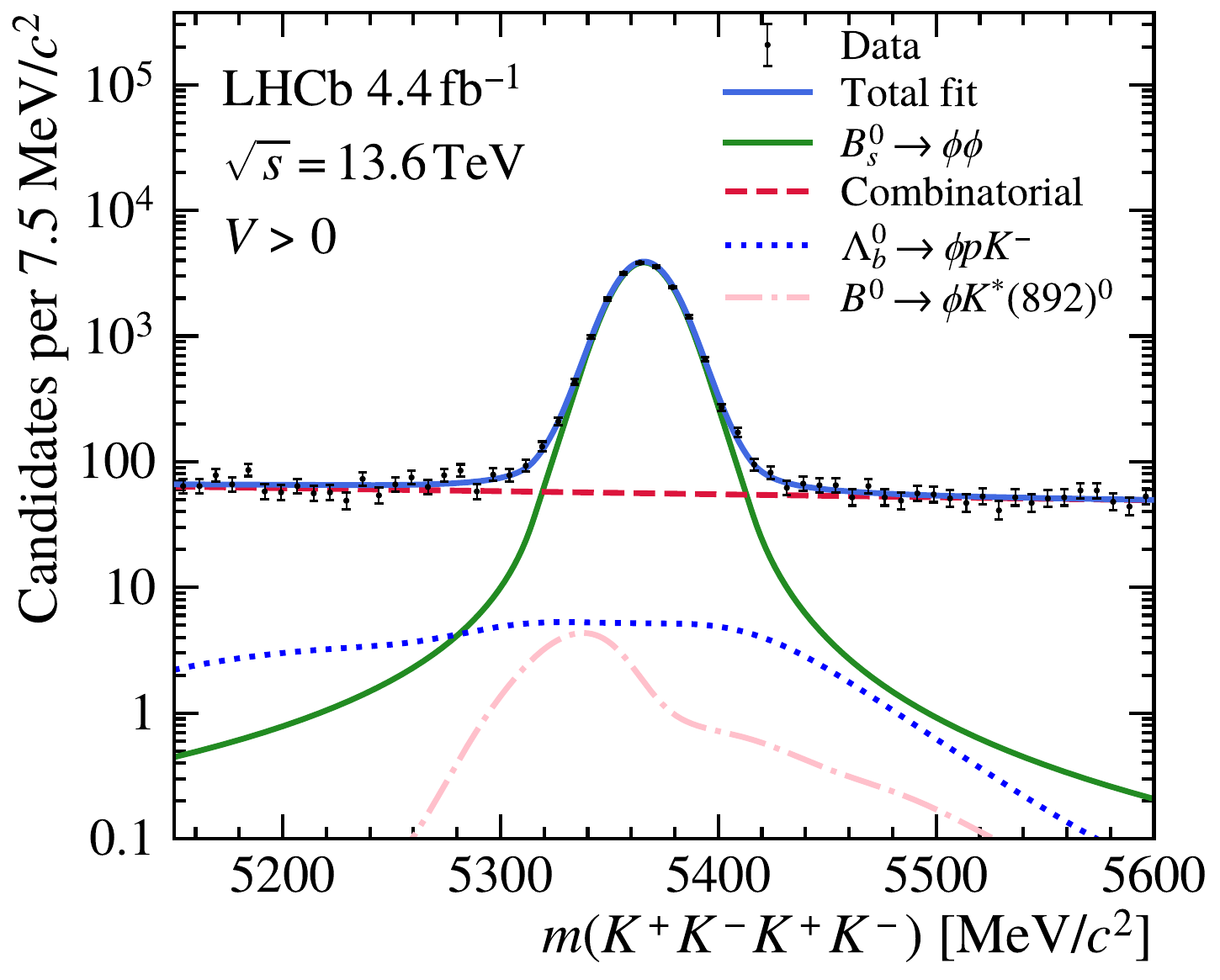}
    \includegraphics[width=0.49\linewidth]{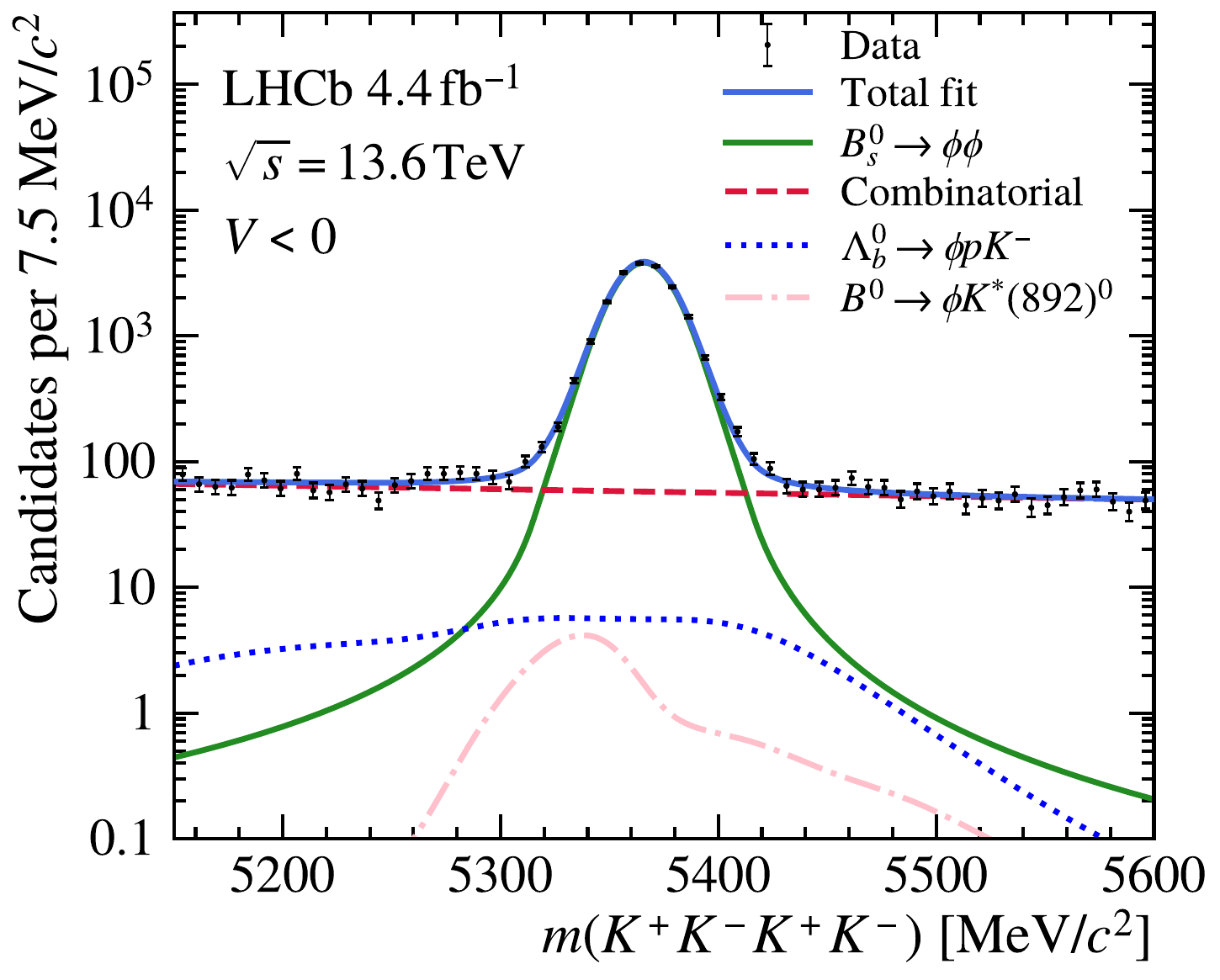}
    \caption{Invariant-mass distribution $m(\Kp \Km \Kp \Km)$ and simultaneous fit result summed over all data blocks, split between (top left) positive  and (top right) negative  $U$, and (bottom left) positive  and (bottom right) negative  $V$ data samples. }
    \label{fig:Blinded_TP_fits}
\end{figure}

The yields in the positive and negative triple-product categories are parameterised in terms of the total signal yield for $N$, and their asymmetry $A_U$ or $A_V$ with \mbox{$N_{\pm}=\frac{1}{2}N(1\pm A_U)$} or \mbox{$M_{\pm}=\frac{1}{2}N(1\pm A_V)$} following Eqs.~\ref{eq:au} and \ref{eq:av}. The triple-product asymmetry, $A_U$ or $A_V$, is shared between all data-taking blocks, whereas the total signal yields are allowed to vary independently between the data blocks. For the combinatorial background, both the total yields and the asymmetries are allowed to vary independently between data blocks. The total yields of peaking background are Gaussian-constrained using their estimated central values and uncertainties. The background yield from the $\decay{\Lb}{ \phi\proton\Km }$ decay mode is estimated by using the data yield of candidates that do not meet the veto requirement together with the veto efficiency determined from the simulation. The yield from the $\decay{\Bd}{\phi \Kstar(892)^0}$ decay mode is estimated using the fragmentation fraction~\cite{LHCb-PAPER-2020-046}, the branching fractions of $\decay{\Bd}{\phi \Kstar(892)^0}$ and $\decay{\Bs}{\phi\phi}$~\cite{PDG2026}, together with the corresponding selection efficiencies obtained from simulation. The peaking background asymmetries are also Gaussian constrained with central values of 0\% and uncertainties of 25\% chosen as a conservative assumption based on measured asymmetries \cite{LHCb-PAPER-2013-012,LHCB-PAPER-2018-001}. Figure~\ref{fig:Blinded_TP_fits} shows the fit result summed across the data blocks.

\begin{figure}[htbp]
\begin{center}
\includegraphics[width=0.75\linewidth]{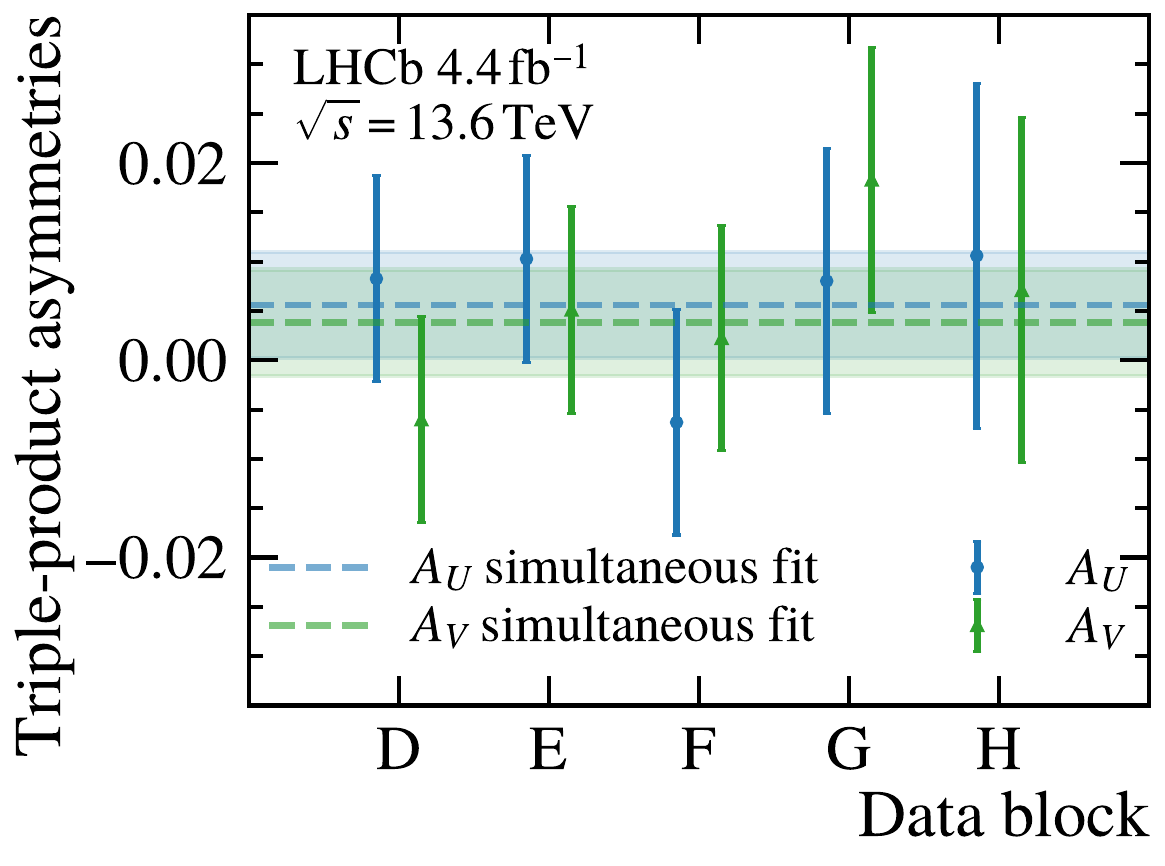}
\caption{Triple-product asymmetries $A_U$ and $A_V$ and their statistical uncertainties as error bars are shown for each data block together with the simultaneously fitted values and their statistical uncertainties as error bands. Within statistical uncertainties good agreement is observed  between $A_U$ and $A_V$ results in each data block and overall.}
\label{fig:tpa_per_block}
\end{center}
\end{figure}

\section{Results and systematic uncertainties}
\label{sec:results}
From the invariant-mass fits, the triple-product asymmetries are determined to be
\begin{align*}
A_U &= 0.0056 \pm 0.0054, \\
A_V &= 0.0038 \pm 0.0054,
\end{align*}
where the uncertainties are statistical.
These results of $A_U$ and $A_V$ are consistent with zero. This is illustrated in Fig.~\ref{fig:UV}.
The distributions of $U$ and $V$ show good agreement between data and simulation, generated with no triple-product asymmetries.
To check the robustness of the results, separate fits of the triple-product asymmetries are made for each data block, which were recorded with different polarities of the magnetic field.
Figure~\ref{fig:tpa_per_block} shows the
fitted $A_U$ and $A_V$ values for each data block together with the simultaneously fitted $A_U$ and $A_V$ results.
Good agreement among the five data blocks is observed within statistical uncertainties.

Systematic uncertainties on the triple-product asymmetries are summarised in Table~\ref{tab:TPA_systtable}.
It is  assumed that the systematic uncertainties in $A_U$ and $A_V$ are fully correlated and the largest observed bias is assigned as  systematic uncertainty.
The requirements made by the trigger and selection on the candidate decay-time and displacement from the primary vertex lead to a loss of candidates at both low and high decay times, as shown in Fig.~\ref{fig:mccomp}. To evaluate a systematic uncertainty due to the decay-time acceptance, pseudoexperiments are generated with and without time-acceptance effects, for scenarios with and without  $\CP$ violation. Conservatively, the largest deviation of 0.0022 in the bias of the distributions of $A_U$ or $A_V$ from pseudoexperiments without time-acceptance effects  is assigned as  systematic uncertainty for $A_U$ and $A_V$. This is the dominant systematic uncertainty in this analysis. The geometric coverage of the LHCb detector also leads to an angular acceptance. The uncertainty due to this is studied in a similar way and leads to an uncertainty of $0.0010$.

The systematic uncertainty resulting from the choice of signal and background mass models is evaluated using the discrete profiling method~\cite{Dauncey:2014xga}. As alternative signal models, various combinations of a Gaussian, Student's-$t$, and Crystal Ball functions are considered. A Chebyshev polynomial is used as an alternative model for the combinatorial background. Based on these studies, an uncertainty of $0.0001$ is assigned. The influence of the peaking background modelling is studied by performing fits where the yields of these components are constrained, unconstrained, and fixed to zero. The largest bias seen in these studies, $0.0006$, is assigned as a systematic uncertainty. The total systematic uncertainty on the triple-product asymmetries $A_U$ and $A_V$  is $0.0024$, which is determined by adding all uncertainties in quadrature.

\begin{table}[tb]
\centering
\caption{Systematic uncertainties on the triple-product asymmetries $A_U$ and $A_V$.}
\begin{tabular}{lc}
Source &  Systematic uncertainty \\ \hline
Time acceptance &  0.0022 \\
Angular acceptance &  0.0010 \\
Signal and background models & 0.0001 \\
Peaking background & 0.0006 \\ \hline
Quadrature sum & 0.0024  \\
\end{tabular}
\label{tab:TPA_systtable}
\end{table}

\section{Summary}
\label{sec:summary}
Using a data sample corresponding to an integrated luminosity
of $4.4\invfb$, collected during 2024, the triple-product asymmetries in the decay $\decay{\Bs}{ \phi\phi}$ are measured to be
\begin{align*}
A_U = 0.0056 \pm 0.0054\stat \pm 0.0024\syst, \\
A_V = 0.0038 \pm 0.0054\stat \pm 0.0024\syst.
\end{align*}
These results agree with the Standard Model prediction that $\CP$ violation is negligible in this decay. They are in good agreement with those reported in Ref.~\cite{LHCb-PAPER-2019-019} and improve the precision by a factor of two.

This is the first study of a charmless $b$-hadron decay with the upgraded LHCb detector.
The results presented here are combined with those from the study using Run 1 and 2 data given in Ref.~\cite{LHCb-PAPER-2019-019} by performing a weighted average. In the averaging procedure, statistical and systematic uncertainties are added in quadrature and it is assumed that all uncertainties are uncorrelated between the two measurements. This gives
\begin{align*}
A_U &= 0.0038 \pm  0.0053, \\
A_V &= 0.0002 \pm 0.0053.
\end{align*}

This study demonstrates the large gain in signal yield for decay modes with fully hadronic final-states facilitated by the move to the full software trigger. This is the first step towards a future time-dependent measurement of the \CP-violating phase $\phi^{\squarkbar \squark \squarkbar}_{\squark}$ with $\decay{\Bs}{ \phi\phi}$ decays, using Run~3 data.

\section*{Acknowledgements}
\noindent We express our gratitude to our colleagues in the CERN
accelerator departments for the excellent performance of the LHC. We
thank the technical and administrative staff at the LHCb
institutes.
We acknowledge support from CERN and from the national agencies:
ARC (Australia);
CAPES, CNPq, FAPERJ and FINEP (Brazil);
MOST and NSFC (China);
CNRS/IN2P3 and CEA (France);  %
BMFTR, DFG and MPG (Germany);
NKFIH (Hungary);              %
INFN (Italy);
NWO (Netherlands);
MNiSW and NCN (Poland);
MEC/IFA (Romania);
MICIU and AEI (Spain);
SNSF and SER (Switzerland);
NASU (Ukraine);
STFC (United Kingdom);
DOE NP and NSF (USA).
We acknowledge the computing resources that are provided by ARDC (Australia),
CBPF (Brazil),
CERN,
IHEP and LZU (China),
IN2P3 (France),
KIT and DESY (Germany),
INFN (Italy),
SURF (Netherlands),
Polish WLCG (Poland),
IFIN-HH (Romania), %
PIC (Spain), CSCS (Switzerland),
GridPP (United Kingdom),
and NSF (USA).  %
We are indebted to the communities behind the multiple open-source
software packages on which we depend.
Individual groups or members have received support from
RTP (Australia), %
FWO Odysseus grant G0ASD25N (Belgium), %
Key Research Program of Frontier Sciences of CAS, CAS PIFI, CAS CCEPP (China);
Minciencias (Colombia);
EPLANET, Marie Sk\l{}odowska-Curie Actions, ERC and NextGenerationEU (European Union);
A*MIDEX, ANR, IPhU and Labex P2IO, and R\'{e}gion Auvergne-Rh\^{o}ne-Alpes (France);
Alexander-von-Humboldt Foundation (Germany);
ICSC (Italy);
Severo Ochoa and Mar\'ia de Maeztu Units of Excellence, GVA, XuntaGal, GENCAT, InTalent-Inditex and Prog.~Atracci\'on Talento CM (Spain);
the Leverhulme Trust, the Royal Society and UKRI (United Kingdom).

\appendix

\addcontentsline{toc}{section}{References}
\ifx\mcitethebibliography\mciteundefinedmacro
\PackageError{LHCb.bst}{mciteplus.sty has not been loaded}
{This bibstyle requires the use of the mciteplus package.}\fi
\providecommand{\href}[2]{#2}

\newpage
\centerline
{\large\bf LHCb collaboration}
\begin
{flushleft}
\small
R.~Aaij$^{41}$\lhcborcid{0000-0003-0533-1952},
M.~Abdelfatah$^{74}$,
A.S.W.~Abdelmotteleb$^{62}$\lhcborcid{0000-0001-7905-0542},
C.~Abellan~Beteta$^{56}$\lhcborcid{0009-0009-0869-6798},
F.~Abudin\'en$^{64}$\lhcborcid{0000-0002-6737-3528},
T.~Ackernley$^{66}$\lhcborcid{0000-0002-5951-3498},
A.A.~Adefisoye$^{74}$\lhcborcid{0000-0003-2448-1550},
B.~Adeva$^{52}$\lhcborcid{0000-0001-9756-3712},
M.~Adinolfi$^{60}$\lhcborcid{0000-0002-1326-1264},
P.~Adlarson$^{91,46}$\lhcborcid{0000-0001-6280-3851}
% ...

{\footnotesize \it

% ...
$^{41}$Nikhef National Institute for Subatomic Physics, Amsterdam, Netherlands\\
% ...
$^{46}$National Center for Nuclear Research (NCBJ), Warsaw, Poland\\
% ...
$^{52}$Instituto Galego de F{\'\i}sica de Altas Enerx{\'\i}as (IGFAE), Universidade de Santiago de Compostela, Santiago de Compostela, Spain\\
% ...
$^{56}$Physik-Institut, Universit{\"a}t Z{\"u}rich, Z{\"u}rich, Switzerland\\
% ...
$^{60}$H.H. Wills Physics Laboratory, University of Bristol, Bristol, United Kingdom\\
% ...
$^{62}$Department of Physics, University of Warwick, Coventry, United Kingdom\\
% ...
$^{64}$School of Physics and Astronomy, University of Edinburgh, Edinburgh, United Kingdom\\
$^{65}$School of Physics and Astronomy, University of Glasgow, Glasgow, United Kingdom\\
$^{66}$Oliver Lodge Laboratory, University of Liverpool, Liverpool, United Kingdom\\
% ...
$^{74}$Syracuse University, Syracuse, NY, United States\\
% ...
$^{91}$Department of Physics and Astronomy, Uppsala University, Uppsala, Sweden, associated to $^{65}$\\
% ...
}
\end{flushleft}

\end{document}